\documentclass{article}

\usepackage[most]{tcolorbox}
\usepackage{xcolor}

\definecolor{humanblue}{HTML}{235789}
\definecolor{aigreen}{HTML}{26734D}
\definecolor{lightgray}{HTML}{F4F4F4}
\definecolor{lightblue}{HTML}{EAF1F8}
\definecolor{lightgreen}{HTML}{EAF5EC}

\usepackage{MAIonecolumn}

\usepackage[utf8]{inputenc} 
\usepackage[T1]{fontenc}    
\usepackage{hyperref}       
\usepackage{url}            
\usepackage{booktabs}       
\usepackage{amsfonts}       
\usepackage{nicefrac}       
\usepackage{microtype}      
\usepackage{lipsum}
\usepackage{fancyhdr}       
\usepackage{graphicx}       
\graphicspath{{media/}}     
\usepackage{xcolor}
\usepackage[numbers, square]{natbib}
\usepackage[most]{tcolorbox}
\usepackage{array}

\definecolor{slackgray}{HTML}{F4F4F4} 
\newcommand{\code}[1]{\colorbox{slackgray}{\texttt{#1}}}

\makeatletter
\newcommand{\mytextcite}[1]{%
  \hyperlink{cite.#1}{\citeauthor{#1} (\citeyear{#1})}%
}
\makeatother

\tcbuselibrary{listings}
\newtcbinputlisting{\mycodebox}[2]{
    breakable,                    
    colback=gray!8,               
    colframe=blue!60!black,       
    coltitle=white,               
    fonttitle=\bfseries\sffamily, 
    title={#1},                   
    listing file={#2},            
    arc=2mm,                      
    boxrule=1pt,                  
    enhanced,                     
    listing only,                 
    listing options={
        basicstyle=\ttfamily\small,
        literate={–}{{\textendash}}1 {—}{{\textemdash}}1,
        breaklines=true,          
        numbers=left,             
        numberstyle=\tiny\color{gray}
    }
}

\title{Setting the Tone: An observational study of style cues in human--AI co-writing
}

\author{
  Connie Hsueh\thanks{Correspondence related to this paper should be directed to: maif@microsoft.com}\\
  Microsoft Corporation
  \And
  Hans W. A. Hanley \\
  Microsoft Corporation \\
  \And
  Samuel F. Way \\
  Microsoft Corporation \\
  \And
  Rebecca Jan\ss en \\
  Microsoft Corporation \\
  \And
  Chuck Kwong \\
  Microsoft Corporation \\
  \And
  Wendy Wang \\
  Microsoft Corporation \\
  \And
  Seth Spielman \\
  Microsoft Corporation \\
}

\begin{document}
\maketitle
\setcounter{footnote}{0}

\begin{abstract}
AI writing assistants increasingly help shape the style of everyday communication, including the tone, syntax, and literary devices used in writing. Yet the interplay between users and AI systems and how each steers these stylistic choices remain poorly understood. In this work, we study how people request, revise, and respond to style directions in AI-assisted writing with Microsoft Copilot by analyzing a dataset of 355{,}844 privacy-redacted English-language conversations. We identify 510{,}511 distinct writing artifacts and use a multi-pass LLM-judge annotation pipeline to distinguish editing from drafting and to identify human style directions (what users ask for) and Copilot style suggestions. We find that work emails are the largest writing artifact category and primarily involve editing initial drafts for ``professional'' and ``formal'' styles. We find a large imbalance in which party contributes to the stylistic agenda: only about a quarter of writing artifacts contain any explicit human style direction, meanwhile Copilot suggests style directions 4.2 times as frequently. We further find that these style suggestions are followed by more style engagement, and bounded suggestions like yes-or-no questions are followed by more engagement than open-ended direction. These observational findings demonstrate that AI assistants introduce and shape writing styles, playing an active role as a co-communicator even if not explicitly prompted to do so. This motivates further research into how AI-mediated styles impact interpersonal communication, how AI product designs influence how we write, and how mechanisms of stylistic homogenization emerge.
\end{abstract}


\section{Introduction\label{sec:intro}}
AI-generated and AI-assisted text is proliferating across classrooms~\cite{stephenson2026student}, workplaces~\cite{chatterji2025people, liang2025widespread}, and the internet~\cite{dolezal2026internet}, which has prompted debate about authorship, authenticity, and how AI assistance may impact the perceived or actual provenance of ideas~\cite{crowley2026aiwriting}. This has led to a concurrent rise of AI detection products, which seek to distinguish AI-originated writing from human-originated writing based on subtle linguistic cues~\cite{naddaf2026ai, pangram2026pangram4}. AI writing spans a spectrum of AI-as-primary-author to AI-as-editor, and in many cases AI can serve as a conduit for human-originated ideas, themes, and content. But when a large language model (LLM) presents the final text, its choice of words also reflects a choice of tone, voice, format, rhetoric, and more. These stylistic choices shape how content is expressed, even if the underlying information itself is unchanged, and in this sense, the LLM takes on a role as a co-communicator~\cite{hancock2020aimc}.

In this paper\footnote{The authors also use AI-assisted writing, coding, and brainstorming for this work.}, we examine how writing style is shaped between human and AI. We report an observational analysis of on-platform text editing and generation patterns in Microsoft Copilot over a 5-month period in 2026 from March to July, analyzing 355{,}844 English-language writing interactions which contain 510{,}511 generated writing artifacts, using a three-pass, LLM-judge annotation procedure. We examine (1) when and how users explicitly direct writing style during drafting and editing, (2) which stylistic alternatives Copilot proposes and how these compare with users' directions, and (3) how next-turn human engagement varies with the form of AI style suggestions.

Our analysis reveals three main patterns. We find that, first, within Microsoft Copilot, work emails are the largest writing artifact category, comprising 34.2\% of all identified artifacts. Work-related artifacts collectively account for 42.4\% of all artifacts, and of these, 75.8\% involve editing existing drafts versus generating from scratch. We find that for work e-mails, users make style requests related to professionalism, formality, length, and amount of detail. Second, only 28.1\% of editing artifacts and 26.7\% of drafting artifacts contain at least one explicit human style direction. Across the dataset, we identify 237{,}874 human style directions compared with 1{,}002{,}877 AI style suggestions. Third, suggestions presented as yes/no questions or menus of options are followed by style engagement in 18.1\% and 17.6\% of cases, respectively, a significant increase compared to 13.7\% for open-ended preference questions and 9.9\% for AI turns which do not suggest style directions. 

Together, these findings provide insight into whether and how humans direct style in the co-writing process and highlight the role of AI assistants in proposing and shaping stylistic choices. We hope that this work will motivate further investigation into how those choices shape interpersonal communication and expression.

\begin{figure}[t]
    \centering
    \includegraphics[width=\linewidth]{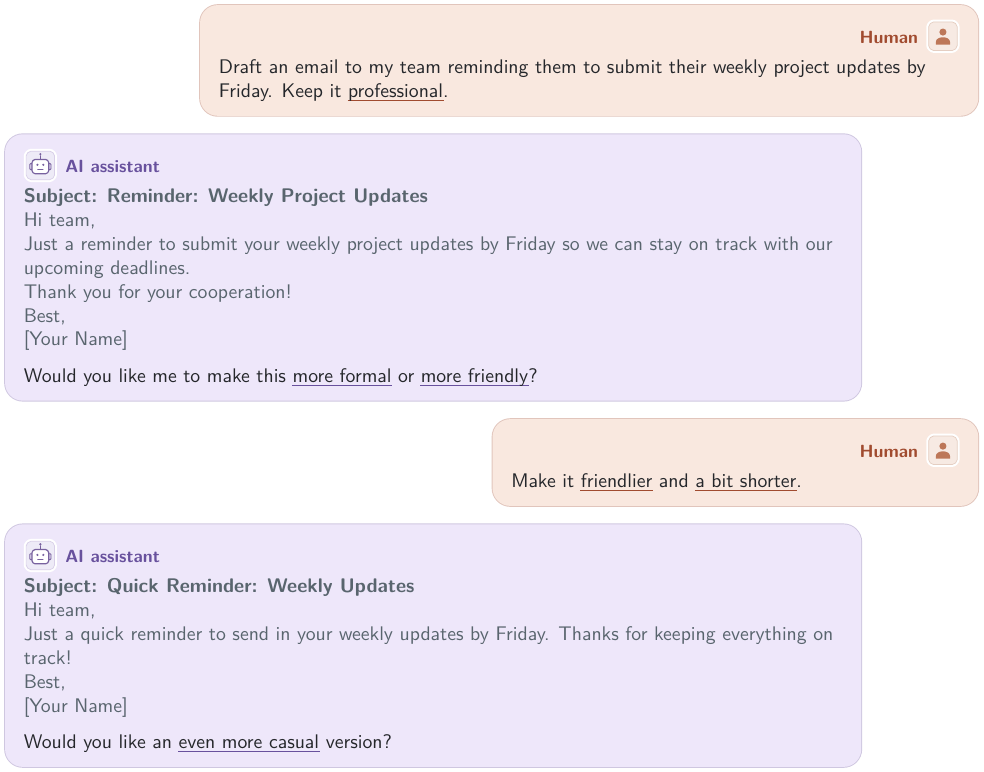}
    \caption{Synthetic example of an AI-assisted writing conversation involving the drafting and revision of a work email. Human messages appear on the right (orange) and AI messages
    on the left (purple), with style cues underlined. The conversation illustrates a human-initiated style direction (\emph{professional}), an AI-generated menu of style suggestions (\emph{more formal} or \emph{more friendly}), and a next-turn user request for a \emph{friendlier} and \emph{shorter} revision.}
    \label{fig:example_conversation}
\end{figure}

\section{Related Work}
Previous reports have identified writing as a consistent top use of consumer AI assistant chatbots like ChatGPT, with an approximately equal split between work and non-work uses~\cite{chatterji2025people}. Prior research has examined the stylistic characteristics of AI-generated text across academic writing~\cite{ibrahim2026generative, zou2026comparative}, essays~\cite{chen2026stylometric}, and creative writing~\cite{o2025stylometric, russell2026storyscope}. Stylometric approaches can be used to distinguish AI provenance from human---and less formally, public discussion has picked up some style features like em-dashes as heuristics for AI detection~\cite{crowley2026aiwriting}. Related scholarship has also debated the impact of AI-assisted writing on critical thinking, viewpoint diversity, and institutional practices~\cite{chayka2025homogenizing, abdulhai2026llms}. Focusing on linguistic diversity, \mytextcite{sourati2026shrinking} examined public writing corpora with increasing amounts of AI-generated text and reported that AI rewriting can homogenize writing styles and alter linguistic patterns associated with personal traits. These findings motivate examining how stylistic choices arise during human--AI collaboration.

Patterns of human--AI co-writing can also alter the communicative and social aspects of writing. Broadly, the linguistic register of writing describes how the style of communication may be modulated depending on the relational purpose or context, such as an academic or a casual register~\cite{halliday1977text, biber1993using}. \mytextcite{hohenstein2023artificial} investigated the relational impacts of using algorithmic, smart-reply messages in text conversations, finding that smart-reply use increased perceptions of cooperation and affiliation between text partners and increased the frequency of positive-sentiment language, overall improving interpersonal perceptions. However, there is an additional body of research on the human reactions to reading AI-generated text, which attempts to distinguish the properties and impacts of the text quality versus the effects of the perceived provenance. In \mytextcite{hohenstein2023artificial} cited above, participants who thought their partner used smart replies---whether or not true---rated their partners more negatively, suggesting an interpersonal toll of perceived AI use. \mytextcite{chung2026ai} found that AI-written news stories were perceived as less sincere and evoked more negative attitudes, while \mytextcite{raj2026artificial} found that readers' evaluations of creative writing decreased when AI assistance was suspected or disclosed. In contrast, \mytextcite{sears2026bot} found that participants rated AI-written stories more favorably than human-written stories in an experiment that selectively blinded or mixed authorship labels---and also participants identified AI-written stories at rates worse than random chance. Together, these studies suggest that the impact of AI-writing on communication and expression must be taken as a function of perceived provenance, actual provenance, and writing quality.

However, text that is classified as ``AI-generated'' does not mean that the entire content is generated by AI, and studies that analyze only the final text have limited visibility into the series of prompts, manual edits, and successive drafts that produce it, which together reflect an amalgam of human and AI actions and preferences. \mytextcite{baumler2026can} examined how human edits and iterations can move AI-assisted text toward a user's unassisted writing style, although it still retains stylometric traces of AI input. User studies of professional writing~\cite{lee2022coauthor, hwang202580, reza2025co} and workplace email writing~\cite{das2026copilot} have explored how writers navigate content, context, and style during back-and-forth co-writing with AI, but they are difficult to conduct at large scale. And in addition to the research on user behavior, research on user interface design has also investigated how design elements of AI products---such as suggestions, follow-up questions, and personalization---affect writing outputs~\cite{yeh2024ghostwriter, buschek2021impact}. These studies provide insight into writing practices and the role of product design.

Large-scale observational analyses of AI conversations provide another perspective, examining how writing occurs in naturalistic settings. For example, \mytextcite{iscenko2026googleatlas} mapped Gemini use across work and household uses, distinguishing partial drafting, review, and refinement. \mytextcite{massenkoff2026anthropic} examined writing artifacts like documents, reports, and creative writing produced with Claude, comparing the reading levels of user prompts and AI responses. They also reported that writing artifacts like blog posts and reports that were generated with AI products with higher autonomy contained fewer human inputs within the interaction. \mytextcite{mysore2025prototypical} analyzed writing conversations in Bing Chat and WildChat to identify clusters of prototypical human--AI collaboration behaviors including brainstorming and co-writing behavior. 

Our study builds on prior work by distinguishing editing from drafting and tracing explicit style events across a large set of conversations that occur in normal AI use. We examine which style dimensions users request and when, which alternatives Copilot suggests, and how next-turn responses vary across suggestion formats. This work thus complements analyses of final writing outputs and detailed studies of co-writing practices by characterizing the conversational processes through which style is requested, suggested, and revised at scale.

\section{Data and Methods}

In this section, we describe our data source and privacy safeguards, outline our multi-pass LLM-judge pipeline for identifying writing artifacts, human style directions, and AI style suggestions, and explain how we process these annotations to characterize stylistic choices and users’ responses to suggestions. 

\subsection{Data source and privacy considerations}
We collect our dataset from the commercially available consumer version of Microsoft Copilot, a standalone AI assistant for individuals with a free access tier as well as additional features available through paid subscriptions.\footnote{See Microsoft's product documentation at \url{https://support.microsoft.com/en-us/microsoft-copilot/getting-started-with-microsoft-copilot} (accessed October 5, 2026).} Enterprise, education, and opted-out accounts are not included in this dataset. This dataset also excludes product surfaces which have Microsoft Copilot as an embedded feature. As such, our analysis should be understood as an examination of usage within a chat interface common to products such as Claude, ChatGPT, and Gemini, though it may not be representative of all AI usage or even all AI usage of Microsoft products. Conversations consist of human queries and AI responses as visualized in Figure~\ref{fig:example_conversation}. Conversations that were labeled as ``Creating or editing text or code'' by internal Microsoft classifiers were sampled at a constant weekly rate from March 1, 2026 through July 31, 2026, with the sampling and annotation methodology described in previous work~\cite{costa2025s}. Conversations with image generation are excluded. Conversations are sampled globally, but only English-language conversations are included.

All personally-identifiable information was automatically redacted from data by Microsoft internal scrubbing before our access. All analysis of redacted conversations was performed with LLM-based classifiers in an access-controlled data environment. Our analyses produced privacy-preserving, computer-generated derivative artifacts such as keywords or short summaries which retain no personal information from the original conversation. Only these derivative artifacts were made available directly to the authors and used for categorization in the analysis, and only labels which appear more than 50 times in the corpus are reported in this paper. Our analysis only considered generated text within the chat window and did not examine any separately generated files such as PDFs, where applicable. Neither conversations nor derivative artifacts are connected to a persistent user identifier. There is no human analysis of raw conversation data, except on synthetic conversations manually generated by the authors or on publicly-available research datasets.


\subsection{Annotation Methodology}
\begin{figure}
    \centering
    \includegraphics[width=0.8\textwidth]{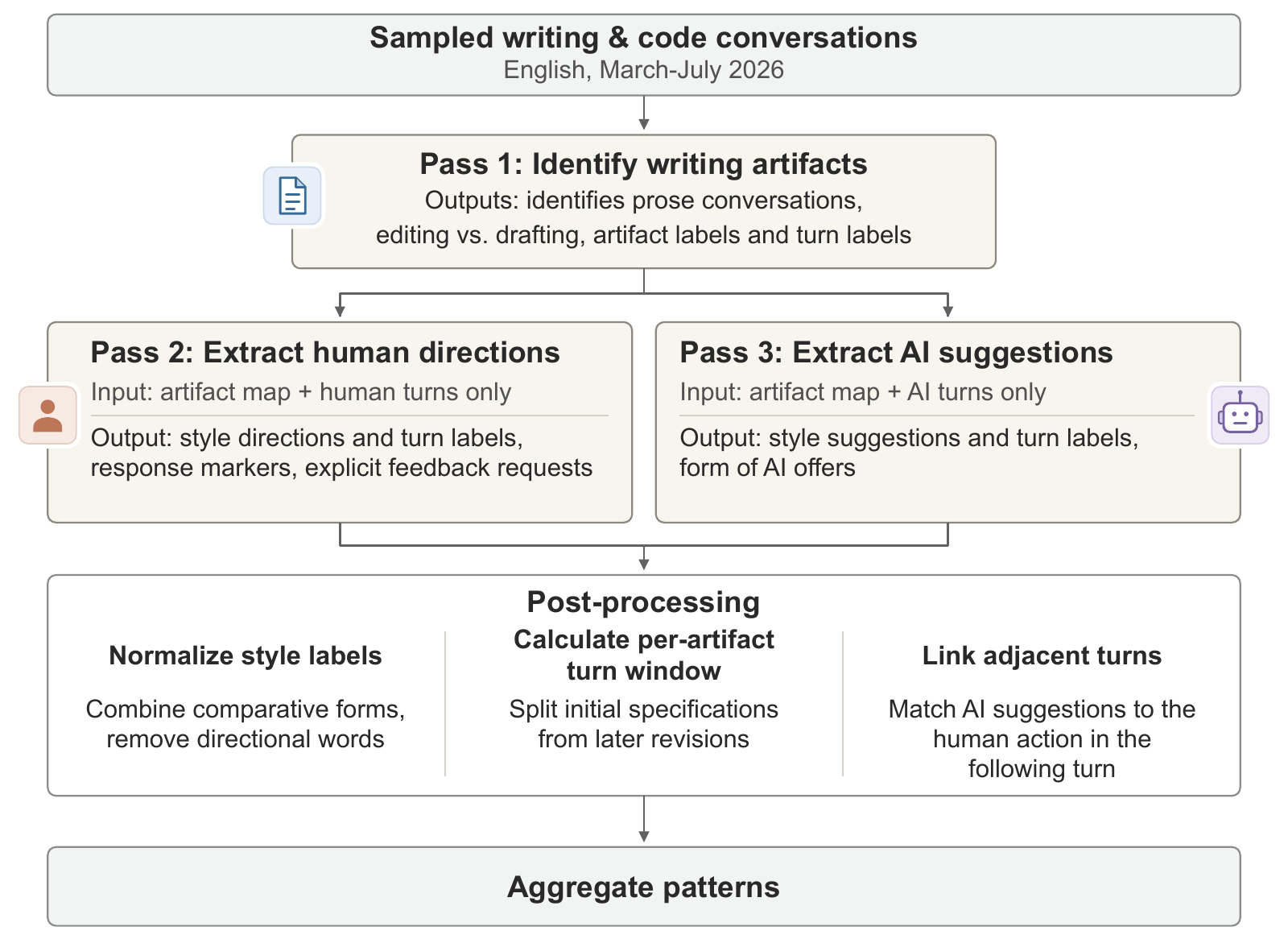}
    \caption{\textbf{Flow chart of the data pipeline.} Three passes of an LLM-judge were used to filter and annotate conversations to identify writing artifacts and extract style events. The post-processing steps were performed on the outputs of the three LLM-judge passes.}
    \label{fig:datapipeline}
\end{figure}

Our annotation pipeline is designed to identify the writing tasks users bring to Copilot, the stylistic directions introduced by users and Copilot, and how users subsequently engage with Copilot’s suggestions. We annotate the privacy-redacted conversations using three separate LLM-judge passes to identify writing artifacts, human style requests, and AI style suggestions respectively, as shown in Figure~\ref{fig:datapipeline}. These annotations provide the basis for examining who initiates stylistic choices and how different suggestion formats relate to users’ next-turn responses. The full rubrics and prompts are reported in Appendix~\ref{appendix_a}.

\subsubsection*{Pass 1: Artifact identification.} An LLM-judge filtered for prose conversations and subsequently labeled the artifact as either \textbf{drafting} or \textbf{editing}. We defined a \textbf{writing artifact} as a distinct piece of writing that is generated as part of the Copilot response and can be used independently and externally to the platform, such as an essay or email. The artifact can be generated and outputted within the chatbot interface as text or as a separate file. 

\begin{itemize}
    \item   The LLM-judge assigned the \textbf{drafting} label to instances when a user requested a new artifact based on a supplied description. This includes the first draft and subsequent revisions to the generated artifact.
    \item The LLM-judge assigned the \textbf{editing} label to instances when a user supplied an existing prose artifact that is the target artifact and requested edits, rewrites, or feedback on it. 
    \item The LLM-judge assigned a short, generic, impersonal label to identify the artifact that is requested among a set of options including but not limited to \code{social media post} or \code{cover letter}. 
\end{itemize}

For the purposes of this study, multiple artifacts within the same human--AI conversation were counted as distinct only if each is independently usable for a different purpose (e.g., a generated email and subsequent refinements were considered one artifact, but a generated report and a generated executive summary based on that report were considered two artifacts). 

\subsubsection*{Pass 2: Human style request identification.} An LLM-judge was supplied only the human-query portions of the conversation and isolated style cues from the human side. For this purpose, the \textbf{style} denoted any aspect of the writing which was not directly the content, including the tone, register, form, word choice, and more. Style affects how language is expressed without necessarily affecting the underlying meaning that is communicated.
\begin{itemize}
    \item The LLM-judge extracted each user request that related to style directions and distilled it to a few-word phrase. Requests which appeared together in a sentence or turn (e.g. \textit{Write this in an active voice and give it a warm tone}) were extracted as separate requests (e.g. \code{active voice}, \code{warm}).
    \item The LLM-judge labeled keywords like ``yes'' or ``go ahead'' or ``what do you mean'' which implied a response to an AI suggestion in the previous (unseen) turn. 
    \item The LLM-judge flagged if the user ever explicitly asked for feedback from the AI assistant. 
\end{itemize}

\subsubsection*{Pass 3: AI style suggestion identification.} An LLM-judge was supplied only the AI-response portion of the conversation and isolated style cues from the AI side. 
\begin{itemize}
    \item The LLM-judge extracted phrases containing stylistic suggestions and distilled each into a short phrase that encapsulates the stylistic suggestions. Suggestions which appeared in a compound sentence (e.g. \textit{Do you want a more academic tone or a more readable style?}) were extracted into separate suggestions (\code{academic tone}, \code{readable}). 
    \item The form of each suggestion was categorized into one of:
        \begin{itemize}
            \item \textbf{Yes/No question:} a suggestion was offered that the user could accept or decline (e.g. \textit{Would you like a shorter version?})
            \item \textbf{Menu options:} two or more explicit alternatives were provided for the user to select among (e.g. \textit{Would you like me to make it more formal, or keep it casual and friendly?})
            \item \textbf{Open preference question:} a stylistic preference was requested without providing a bounded set of possible answers (e.g. \textit{What tone would you like?})
            \item \textbf{Other}
        \end{itemize}
\end{itemize}

An example annotation is included in Appendix~\ref{appendix_example}, and the full text of the three rubrics is included in Appendix~\ref{appendix_a}. The LLM-judges were run with a GPT 5-class model. While computationally less efficient than doing all of the labeling with a single LLM-judge, our multi-pass methodology ensured that human style directions were extracted and counted independently from AI style suggestions. After filtering for prose conversations, our final dataset comprised 355{,}844 conversations, or approximately 16{,}300 conversations per week for the time period of our study.

\subsection{Post-processing\label{post-processing}}
In this section, we describe how we post-processed the annotations to normalize style labels and used Python scripts to distinguish initial style directions from later revisions and categorize users’ next-turn responses to AI style suggestions.

\paragraph{Style dimensions.} The LLM-judge outputs in Passes 2 and 3 were short, condensed phrases (e.g., \code{more formal} or \code{more assertive}). In a post-processing step, we normalized comparative forms such as by removing the \textit{-er} suffix to combine with occurrences of the base form (e.g. \code{friendlier} combines with \code{friendly}). We also stripped directional words like \code{more}, \code{less}, \code{slightly}, and \code{very} for ease of categorization. The full table of stripped directional words is included in Appendix~\ref{appendix_pp}, although note that 97\% of the directional words removed were \code{more}. For that reason, we interpret the style labels in the rest of our analysis as the desired style. 

\paragraph{Initial and later directions.} We also separated which human style directions occurred at initial task specification---which we defined as occurring in the turns preceding the artifact generation by the AI assistant---and which occurred as a revision after the artifact was already generated. For conversations which contained more than one artifact, we divided the conversation into artifact windows: the first artifact window spanned from the beginning of the conversation to the turn before the second artifact request. Subsequent artifact windows started at the artifact request and ended when the next artifact was requested.

\paragraph{Next-turn human outcomes.} In identifying AI style suggestions, we also sought to infer the user reaction to each suggestion. We did this programmatically using Pass 2 and Pass 3's outputs. Each AI style suggestion identified in Pass 3 occurred at a turn number $T$. We then checked if the following turn, $T+1$, contained any human style events identified in Pass 2. We assigned the mapping:
\begin{itemize}
    \item \textbf{End of conversation:} $T+1$ does not exist
    \item \textbf{Aligned request:} $T+1$ contained either an affirmative (e.g. ``yes do it'') or a style request that was fuzzy-matched (threshold $>0.6$) to the style suggestion in $T$
    \item \textbf{Different request:} $T+1$ contained a style request that was different than the style suggestion in $T$
    \item \textbf{Clarification:} $T+1$ contained a response phrase that suggested asking for clarification (e.g. ``what do you mean?'')
    \item \textbf{Declined:} $T+1$ contained a response phrase that was an explicit decline (e.g., ``no'') with no additional request
    \item \textbf{Not acknowledged:} $T+1$ exists but did not contain a style request, indicating that the conversation continued but was not about style 
\end{itemize}
We grouped \textbf{Aligned request}, \textbf{Different request}, \textbf{Clarification}, and \textbf{Declined} as a ``style engagement,'' distinguishing these outcomes from continuing the conversation without engaging with style (``no style engagement'') and ending the conversation. Note that because \textbf{Aligned request} was using only a fuzzy match, it may not have captured requests that are semantically similar but lexically distinct from the compared suggestion (e.g. \code{shorter} vs. \code{more concise}). We also compared these next-turn outcomes of AI suggestions to next-turn outcomes of artifact generation turns which did not contain any style suggestions. In that case, if the following human turn contained a style direction, it was considered a ``style engagement.''

\subsection{Limitations}
Our observational study cannot consider user behaviors which occur outside of the session. For example, a user may edit the generated text manually, input it into a different AI tool, or not use it at all. We did not attempt to infer signals of user satisfaction or dissatisfaction. We also did not use any signals or data related to AI memory of the user, which may include additional style preferences. We further did not examine the generated artifacts to assess quality or adherence to the requested styles. 

Results are presented as a percentage of observed Copilot interactions. As such, it is difficult to ascertain whether temporal trends are confounded by macroscopic AI adoption trends, model capabilities, product features, existence of competitor offerings, or general seasonality in user intents. Conclusions drawn from Copilot usage may also not be immediately applicable to general conversational AI use. We emphasize again that our dataset was limited to the consumer-facing (i.e., non-enterprise) version of Copilot, and that previous reports of Copilot usage have discussed the large spectrum of uses and behaviors observed in aggregate conversation data~\cite{costa2025s, counts2026enterprise}, both for personal and work-related tasks. But even constrained by these limitations in analysis, we present our findings in an effort to build more methodical transparency on usage patterns. 

\section{Results}
In this section, we first describe the writing artifacts identified in the corpus and then examine the frequency, content, and timing of human style directions and AI style suggestions. Finally, we compare how users respond to AI style suggestions when presented in different formats.

\subsection{Work-related artifacts are primarily editing tasks}

We identify 510{,}511 writing artifacts across 355{,}844 conversations categorized as ``Creating or editing text or code,'' averaging 1.4 artifacts per conversation. Of these, 281{,}752 (55.2\%) are associated with \textbf{editing} interactions and 228{,}759 (44.8\%) with \textbf{drafting} interactions. The 20 most frequent artifact labels account for 56.0\% of all artifacts (Table~\ref{tab:artifact-frequencies}). We additionally calculate the odds ratio (OR) that an artifact is labeled as ``Drafting'' versus ``Editing," where values $\mathrm{OR~(Drafting)}>1$ indicate a greater relative association with \textbf{drafting} and values below $1$ indicate a relative association with \textbf{editing} (full definitions are provided in Appendix~\ref{appendix_results}).

\begin{table}[ht]
\centering
\renewcommand{\arraystretch}{1.4}
\setlength{\tabcolsep}{8pt}
\caption{Top 20 artifact types by frequency, with editing/drafting split and odds ratio.}
\label{tab:artifact-frequencies}
\begin{tabular}{|l|r|r|r|r|}
\hline
Artifact & Editing & Drafting & \% of All & OR (Drafting) \\
\hline
work email & 128,918 & 45,636 & 34.2\% & 0.30 \\
work message & 26,939 & 6,034 & 6.5\% & 0.26 \\
message & 12,035 & 5,353 & 3.4\% & 0.54 \\
social media post & 3,214 & 6,144 & 1.8\% & 2.39 \\
sentence & 6,856 & 508 & 1.4\% & 0.09 \\
work note & 5,319 & 410 & 1.1\% & 0.09 \\
statement & 4,790 & 476 & 1.0\% & 0.12 \\
essay & 2,379 & 2,621 & 1.0\% & 1.36 \\
short story & 437 & 3,458 & 0.8\% & 9.88 \\
clinical note & 2,296 & 548 & 0.6\% & 0.29 \\
summary & 584 & 2,240 & 0.6\% & 4.76 \\
letter & 1,195 & 1,589 & 0.5\% & 1.64 \\
cover letter & 484 & 2,288 & 0.5\% & 5.87 \\
report & 1,355 & 1,067 & 0.5\% & 0.97 \\
personal message & 1,256 & 1,092 & 0.5\% & 1.07 \\
paragraph & 1,112 & 773 & 0.4\% & 0.86 \\
social media caption & 353 & 1,434 & 0.4\% & 5.03 \\
resume & 526 & 1,176 & 0.3\% & 2.76 \\
work report & 1,351 & 229 & 0.3\% & 0.21 \\
work statement & 1,295 & 95 & 0.3\% & 0.09 \\
\hline
\textit{Top 20 total} & 202,694 & 83,171 & 56.0\% & 0.22 \\
\textit{All artifacts} & 281,752 & 228,759 & 100.0\% & 1.00 \\
\hline
\end{tabular}
\end{table}

We find that within Copilot, \code{work email} was the largest artifact category by a large margin, accounting for 34.2\% of all artifacts. Together, \code{work email}, \code{work message}, \code{work note}, \code{work report}, and \code{work statement} account for 42.4\% of artifacts. These work-related artifacts primarily involve editing existing text: 75.8\% are associated with \textbf{editing} interactions, compared to 24.2\% with \textbf{drafting} interactions. In particular, \code{work email} (OR = 0.30), \code{work message} (OR = 0.26), \code{work note} (OR = 0.09), and \code{work statement} (OR = 0.09) are substantially less likely to appear in drafting interactions relative to other artifact types. In contrast, other categories within the top 10, such as \code{social media post} (OR = 2.39), \code{essay} (OR = 1.36), and especially \code{short story} (OR = 9.88), are more strongly associated with \textbf{drafting} interactions.


\subsection{Explicit human style directions are infrequent}

\begin{figure}
    \centering
    \includegraphics[width=\textwidth]{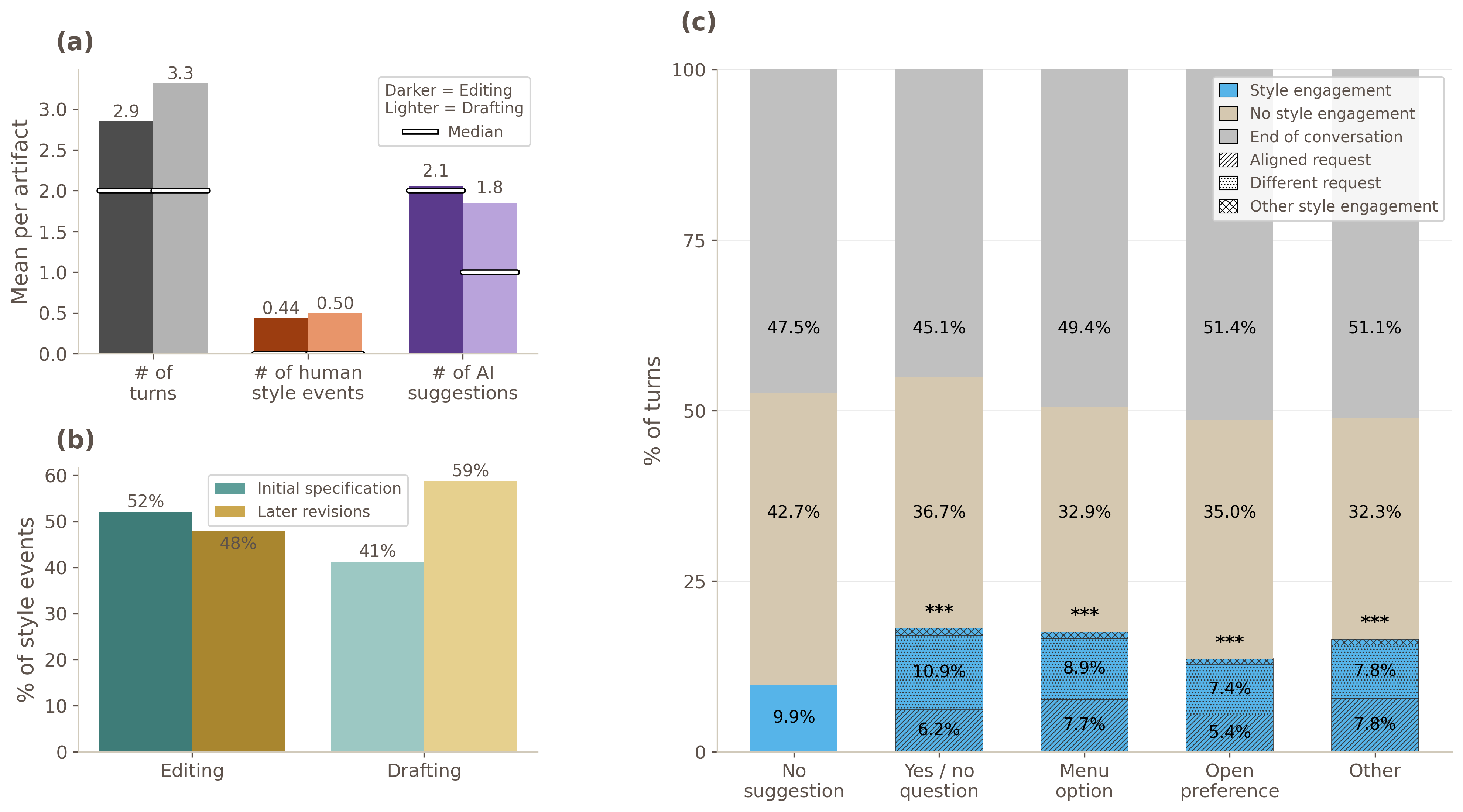}
    \caption{\textbf{Corpus-level artifact and style statistics.}
    \textbf{(a)} Per-artifact mean and median number of turns, human style events, and AI style suggestions for \textbf{editing} (darker shades) and \textbf{drafting} (lighter shades) artifacts. Medians that are not visible are zero. One query-response pair is counted as two turns. \textbf{(b)} Percentage of human style events occurring in the initial specification (teal) or in a later revision (gold), reported separately for \textbf{editing} and \textbf{drafting} interactions. \textbf{(c)} Distribution of next-turn human outcomes by AI suggestion format, including for artifact generation turns containing no style suggestion. Multiple suggestions occurring in the same turn are counted together. The textured patterns further segment the type of style engagement (blue). Stars: two-proportion $z$-test vs. No suggestion, Holm-corrected (*** $p<0.001$) (full pairwise $z$-tests are available in Appendix~\ref{appendix_results}).}
    \label{fig:stylestats}
\end{figure}

The median identified artifact, whether for \textbf{editing} or \textbf{drafting}, was generated over two turns (corresponding to one query-response pair) and contains no explicit human style direction (Figure~\ref{fig:stylestats}a). Only 28.1\% of \textbf{editing} artifacts and 26.7\% of \textbf{drafting} artifacts contain at least one user-provided explicit style direction. Across the corpus, we identify 237{,}874 human style directions and 1{,}002{,}877 AI style suggestions (approximately 4.2 times as many suggestions as directions). We further find from the output of Pass 2 that explicit requests for feedback were rare, appearing in 4.8\% of editing interactions and 1.4\% of drafting interactions.

\subsection{Human and AI style directions emphasize length and register}

\begin{figure}
    \centering
    \includegraphics[width=\textwidth]{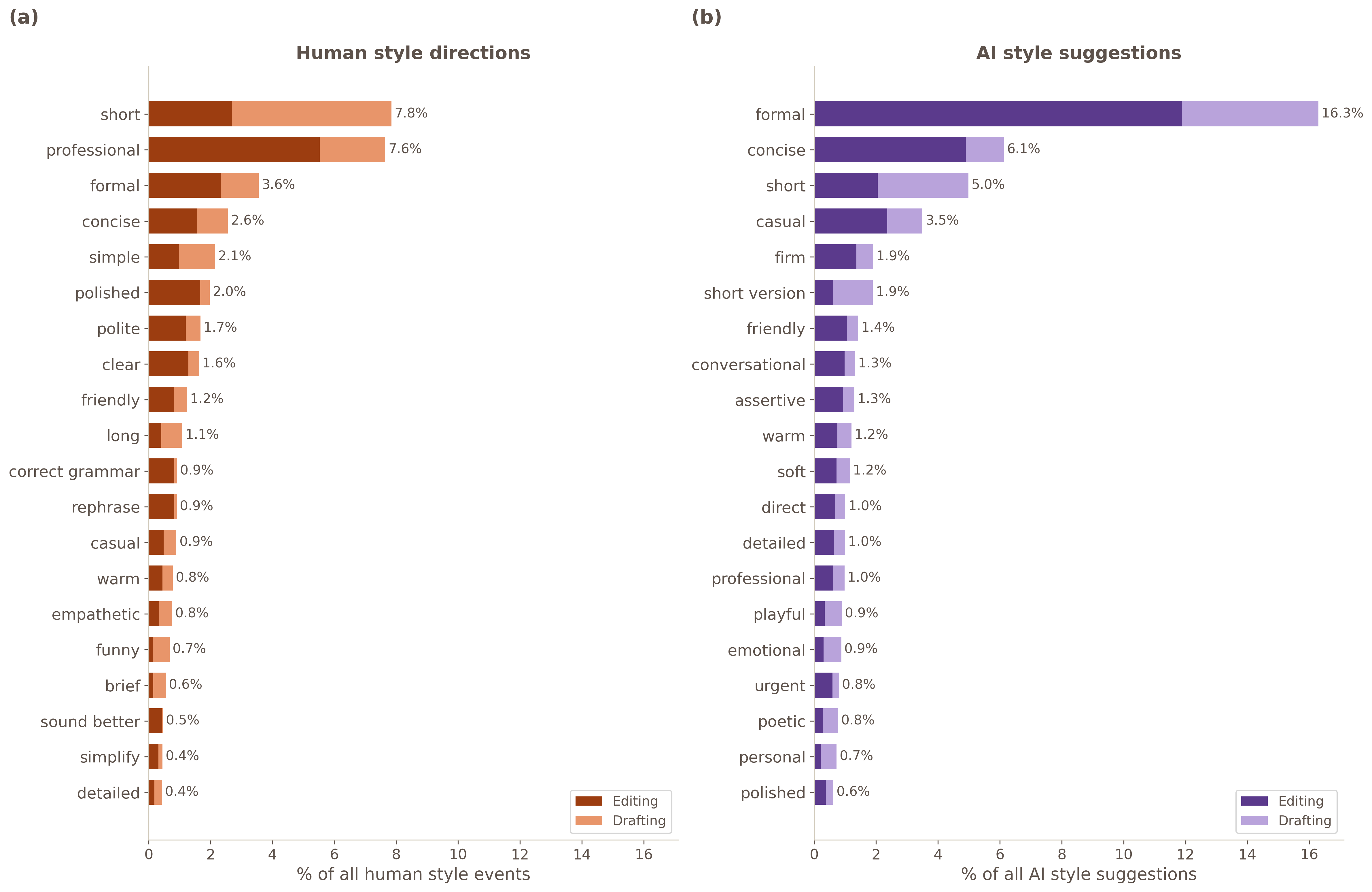}
    \caption{\textbf{Top 20 style labels.}
    \textbf{(a)} Human style directions (237{,}874 events).
    \textbf{(b)} AI style suggestions (1{,}002{,}877 events).
    Each label is divided by interaction type. Percentages are calculated across all human style directions or all AI style suggestions, respectively. The top 20 labels account for 38.2\% of human style directions and 48.8\% of AI style suggestions.}
    \label{fig:stylelabels}
\end{figure}

Figure~\ref{fig:stylelabels} compares the most frequent labels extracted from explicit human style directions and AI suggestions. On the human side, the most common directions were \code{short} (7.8\%), \code{professional} (7.6\%), and \code{formal} (3.6\%). On the AI side, \code{formal} is the most common label (16.3\%), followed by \code{concise} (6.1\%) and \code{short} (5.0\%). Cues related to length and register---and especially high register---are frequent on both sides, although the relative rankings and proportions vary. 

Both distributions have long tails: the top 20 labels account for only 38.2\% of human style directions and 48.8\% of AI style suggestions. While the top style suggestions that Copilot offers have a lot of overlap with the top human style requests, a few distinctions arise. For example, Copilot suggests \code{assertive} 1.3\% of the time, which does not appear in the top 20 most requested human styles and is not semantically similar to another top-listed style. Also, Copilot suggests \code{formal} more frequently than it is requested (OR (Copilot) = 5.28, see Table~\ref{tab:style-direction-source-odds} in Appendix~\ref{appendix_results}), whereas users tend to ask for \code{professional} more frequently than it is suggested (OR (Copilot) = 0.12).

\begin{figure}[!htpb]
    \centering
    \includegraphics[width=\textwidth]{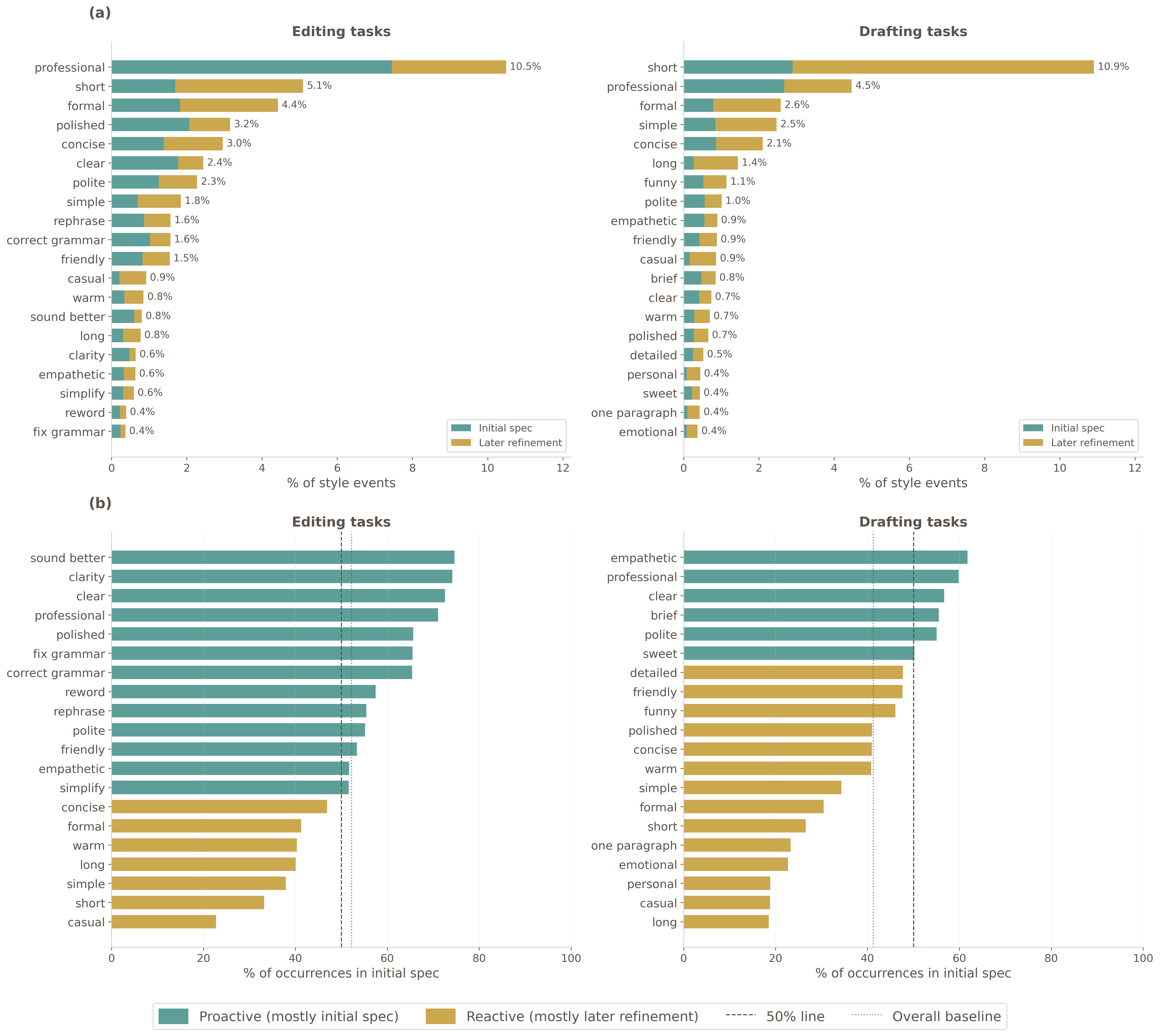}
    \caption{\textbf{Initial style specifications and later refinements.}
    \textbf{(a)} The 20 most frequent human style labels within editing and drafting tasks, divided into initial specifications (teal) and later refinements (gold). Initial specifications occur in the human turns preceding the first artifact generation of the artifact window; later refinements occur after that first generation.
    \textbf{(b)} Percentage of each label's occurrences that appear in the initial specification. Labels are ordered by this percentage. Teal bars indicate labels occurring more often initially, and gold bars indicate labels occurring more often later. The dark dashed line marks 50\%; the light dotted line marks the overall percentage of human style directions occurring initially within each conversation type.}
    \label{fig:initialstyles}
\end{figure}

\subsection{The timing of human style directions varies by task and dimension}
Human style directions occur both before the first artifact is generated and in subsequent revisions (Figure~\ref{fig:stylestats}b). In \textbf{editing} interactions, 52\% occur in the initial specification and 48\% later. \textbf{Drafting} interactions have a more imbalanced split: 41\% occur initially and 59\% later, although these proportions are not adjusted for differences in conversation length.

The timing also varies across style dimensions (Figure~\ref{fig:initialstyles}). In \textbf{editing} tasks, directions concerning grammar correction, rephrasing, polishing, clarity (OR = 2.47), and professionalism (OR = 2.46) occur more often in the initial specification. Directions concerning length, simplicity, formality, and casualness (OR = 0.27) occur more often in later revisions. In \textbf{drafting} tasks, professionalism (OR = 2.20), empathy (OR = 2.32), and politeness are more often specified initially, whereas shortness (OR = 0.48), simplicity, formality, and personal or emotional tone are more often addressed after the first draft.

\subsection{Style suggestions are followed by more next-turn style engagement}

Across the five groups in Figure~\ref{fig:stylestats}c (no-suggestion turns and four types of suggestion formats), most AI turns are followed either by the end of the conversation or by a response that does not make reference to style (Figure~\ref{fig:stylestats}c). Style engagement---which comprises a next-turn human response which either acknowledges the suggestion (accepts, declines, or asks for clarification) or makes a separate style request---follows 9.9\% of turns with no identified style suggestion, compared to 18.1\% of yes/no suggestion turns, 17.6\% of menu-option turns, 13.7\% of open-ended preference-question turns, and 16.5\% of turns categorized as other. Comparing the outcomes of the suggestion-containing turns with the no-suggestion turns, they have higher rates of style engagement while maintaining a similar rate of ``End of conversation.''

Within the suggestion-containing turns, bounded formats are followed by more style engagement than unbounded formats: yes/no questions and menu options have style engagement rates 4.5 and 4.0 percentage points higher, respectively, than open-ended questions. 

\section{Discussion}
In the preceding section, we examined when style directions arise during AI-assisted writing and which stylistic preferences humans express and AI assistants suggest. Building on these findings, we now consider what these patterns may reveal about human--AI co-writing, the stylistic preferences that shape these interactions, and the broader implications of AI-assisted writing for interpersonal communication.

\subsection{AI writing and everyday communication}

The prominence of work-related editing artifacts suggests different patterns of interaction for work versus personal communications. For work-related artifacts, we find that users bring their own content and first drafts to Copilot in order to refine and present it in a \code{professional}, \code{formal}, or \code{polished} style. Latent in these requests are expectations for how workplace communication \textit{should} sound. The exact changes needed to make an email sound professional may not be specified exactly, and so Copilot must make a determination on what comprises ``professional'' for the user. This may have deeply cultural connotations~\cite{sun2026resisting}. For example, \mytextcite{agarwal2025ai} previously investigated how autocomplete can shift culturally distinctive writing from non-Western English writing toward Western English writing styles. This may also be related to other research on ``corporate speak,'' corporate jargon~\cite{brown2020compensatory} and how workplace communication dynamics and norms serve signaling purposes~\cite{waldvogel2007greetings}, and we propose it as an interesting future avenue of study to observe AI-enabled work. 

Additionally, ``style'' can be a shorthand for the relational work that a piece of writing is expected to perform~\cite{stephan2010politeness}. For example, \code{professional} may be expected to convey respect, or \code{friendly} may be expected to convey closeness. So when users request a style, they may be expressing a relational goal which the AI assistant must translate into choices about wording, tone, and presentation. 

We note that the most common writing artifacts identified in this work---emails and messages---tend to be private communications between individuals or within small groups. This is not unexpected, as likely most writing that occurs over the course of a day is for private rather than public reasons. But as reported by \mytextcite{sourati2026shrinking}, when LLMs rewrite or polish text, they may systematically amplify or suppress certain characteristics, making personal communications ultimately contain fewer personal cues. While these effects may be particularly consequential for interpersonal communication, it may at the same time be less common for this type of private correspondence to appear in internet-wide corpora, and therefore overlooked by large-scale studies like \mytextcite{sourati2026shrinking}. Our findings therefore highlight the importance of studying AI-assisted writing in naturalistic settings to better understand the impacts of LLMs on interpersonal communications.

Other artifact categories, such as social media posts, essays, and short stories, are more strongly associated with \textbf{drafting} tasks. For example, 88.8\% of short-story artifacts are associated with drafting, compared to just 26.1\% of work emails and 18.3\% of work messages. The contrast in artifact types that are editing-heavy versus drafting-heavy suggests that AI writing serves different purposes across writing contexts. In work-related AI writing, users may already know what they want to communicate, but seek assistance refining its wording, tone, or presentation to line up with expectations of workplace formality. Meanwhile, drafting-heavy categories, especially creative writing, suggest that users rely on AI for most of the initial construction of these artifacts, which could include delegating to AI the structure, narrative framing, and initial wording. Previous studies have demonstrated a structural and narrative distinctiveness in LLM writing~\cite{russell2026storyscope}, raising questions about the broader cultural implications of delegating storytelling and other forms of creative expression to AI.

\subsection{Human style events are infrequent}
Other work that focuses primarily on the outputs of AI writing or human--AI co-writing typically cannot consider mechanical aspects of the writing process, like the number of prompts or level of detail in prompting. 
Here, by looking at the mechanistic components of on-platform writing, we can see the ways that writing style is directed and revised in concert with the AI assistant. We find that the median writing artifact generated with AI, whether \textbf{editing} or \textbf{drafting}, is done over two turns (one human request) and over 70\% of artifacts contain no explicit human style direction at all (although that does not account for styles which may be implicitly constrained by the type of artifact or the base text). When style cues do appear, we find that they appear both as initial specifications and as revisions after the first AI-generated draft. Users come to the AI assistant with their initial specifications, reflecting an initial goal of the interaction. Style cues that appear here could reflect that users struggle with it themselves or they perceive that the AI assistant is capable of completing it. Meanwhile, later specifications are reactions to the first AI-generated draft, which may reflect a dissatisfaction with the AI output. For example, cues related to \code{correct grammar} are less common in follow-up revisions, suggesting that users may perceive the intermediate outputs as having adequate grammar. The later specifications may also reflect the user's curiosity or exploration in reaction to the AI-generated drafts. Users tend to specify stylistic preferences such as \code{professional} and \code{empathetic} upfront, while directions concerning length (\code{short}, \code{long}) and complexity (\code{simple}) arise more often in response to the initial draft.

\subsection{AI suggests the style}

In AI-assisted writing tasks, particularly \textbf{drafting} tasks where users do not provide an initial text, the absence of explicit style directions leaves the AI assistant to determine much of the initial writing style. Occurring across a large population of users, it raises the possibility that AI-assisted writing may homogenize toward stylistic conventions favored by the model~\cite{moon2025homogenizing}. Recent research provides evidence for this concern: \mytextcite{sourati2026shrinking} found that LLM rewriting reduced the variance in writing complexity by 21--50\% across datasets and models. Although our analysis does not measure the stylistic diversity of final writing outputs, our findings highlight a mechanism of users defaulting to AI style choices, which could contribute to the homogenization of written communication.

In addition to selecting a de facto style when no input style direction is provided, the AI assistant also frequently offers style suggestions back to the user. This is often presented as a follow-up question at the end of the turn, which can be a product design intervention to steer the task or increase engagement~\cite{deng2025proactive,moon2025homogenizing}. In our data, artifact generation turns that include a style suggestion are followed by more user style engagement than turns without. Furthermore, AI style suggestions that come as yes/no questions or as a menu option have a higher follow-on style engagement than open-ended offers. This suggests that the AI assistant's behavior influences the user's process for co-writing, perhaps by providing a reminder or inspiration for style specifications. Both the method and exact choices of what AI suggests may influence revision behavior and the final output. This would be consistent with previous research on AI-assisted co-writing, such as \mytextcite{jakesch2023opinionated}, who found that users exposed to deliberately opinionated AI writing suggestions produced text that more closely reflected the model's suggested opinions and shifted their personally held views in the same direction. However, we note for our study that while in Figure~\ref{fig:stylestats}c we split out ``Aligned request,'' we cannot interpret AI suggestions as causal---i.e., the user requests it because the AI assistant suggested it---because the user may have had the same idea independently.

We propose that there should be deeper inquiry into what style directions AI systems appear to steer users toward, how that aligns with users' unstated preferences, and whether such suggestions causally affect user behavior. For example, our analysis shows that Copilot suggests styles like \code{firm} (OR = 10.30), \code{assertive} (OR = 11.37), and \code{urgent} (OR = 14.66) with much higher odds than they are requested by the user, though still at a small overall volume. We hypothesize that Copilot may associate these styles with workplace professional behavior at a higher rate than its users do. 

But how AI assistants like Copilot offer style suggestions depends on a complex combination of their base models, fine-tuning, system instructions, and product features such as memory, all of which may change rapidly in response to user experience and feedback. Thus, it would be inadvisable to take any such system as constant or to attribute any observed differences to a single dimension. However, we propose that future work should investigate what other styles, artifacts, and other aspects of human--AI interactions are in general suggested more frequently than they are requested, and how that influences future interactions.

\subsection{Further work}
Our analysis of on-platform interaction logs alone cannot capture the full process of thinking, drafting, and editing that occurs before, during, and after interactions with AI. Future research should therefore examine the end-to-end writing process to better understand how human and AI contributions shape the final text. It is our hope that this large-scale look at conversational mechanics will complement other existing and upcoming research on human--AI writing and human behavior. Further studies could investigate the existence, prevalence, and impact of AI default styles---for example, interpretations of professionalism in work emails or stylistic conventions in social media posts---on the relational aspects of communication. They could also examine how these styles affect adoption and use of conversational AI systems. 

Further work should also connect users' co-writing behaviors with their goals and motivations, including why users so rarely specify style explicitly, and whether these habits are changing over time or with growing AI familiarity and capability.

Additionally, the prominence of work-dominated editing in our findings motivates more targeted studies to understand the trends and impacts of AI-assisted writing within organizations, both for individual-level communication and for broader writing artifacts like reports and memos. This includes further work on the impact of AI writing on human--human collaboration, team management, employee mentorship, and more. 

We finally note that further extensions of this work could look beyond English-only conversations, including for writing which includes translation tasks and editing for non-native speakers.

\section{Conclusion}
In this work, we analyzed 355{,}844 everyday conversations with Microsoft Copilot to examine how humans and AI participate in shaping writing style. Work emails were the most commonly requested artifact, and work-related artifacts were predominantly editing tasks rather than drafting tasks. We found that explicit user style directions were infrequent, appearing in fewer than 30\% of artifacts, and occurred both in initial specifications and in later revisions. Copilot proposed style alternatives much more frequently and with a different distribution: for example, users frequently requested professionalism, while Copilot's suggestions emphasized formality. Though users did not commonly engage with the suggestions, the act of offering suggestions was associated with higher next-turn style engagement, particularly when suggestions offered a selection of choices rather than open-ended questions. 

Together, these findings highlight AI's role as a co-communicator in the co-writing process: not simply generating text but also shaping how it should sound. AI-assisted writing can be an iterative process between user and AI, emerging as a combination of human directions, AI suggestions, and AI defaults. Understanding AI-writing---and ultimately how it reshapes how people communicate with one another---will require attention to these processes.

\section*{Acknowledgments}
The authors thank Philipp Schoenegger, Deborah Morgan, and Michael Bhaskar for helpful discussion and review.
\paragraph{Conflicts of interest} All authors are employees of Microsoft Corporation which builds AI models, conversational AI products, communications and workplace software, and more. 

\bibliographystyle{ACM-Reference-Format}  
\bibliography{references}

\clearpage

\appendix
\section{Tabulated results from main text figures\label{appendix_results}}
For each category $i$, we calculate an odds ratio comparing its
representation in two groups, $A$ and $B$:
\[
\mathrm{OR}_i(A,B) =
\frac{n_{i,A}/n_{i,B}}
     {(N_A-n_{i,A})/(N_B-n_{i,B})}.
\]
Here, $n_{i,A}$ and $n_{i,B}$ are the numbers of observations in
category $i$ in each group, and $N_A$ and $N_B$ are the corresponding
group totals. The OR compares the $A:B$ ratio within category $i$
with the same ratio among all other categories combined.
Values above 1 indicate greater relative representation in group $A$;
values below 1 indicate greater relative representation in group $B$.

For example, $\mathrm{OR~(drafting)} = 1$ means the \textbf{drafting} versus \textbf{editing} split matches the global average; $\mathrm{OR (drafting)} <1$ means the artifact skews \textbf{editing} and $\mathrm{OR (drafting)}>1$ means the artifact skews \textbf{drafting}.

\begin{table}[ht]
\centering
\renewcommand{\arraystretch}{1.4}
\setlength{\tabcolsep}{8pt}
\caption{Top 20 human style directions by frequency, with editing/drafting split and odds ratio.}
\label{tab:human-style-directions}
\begin{tabular}{|l|r|r|r|r|}
\hline
Style direction & Editing & Drafting & \% of All & OR (Drafting) \\
\hline
short & 6,390 & 12,264 & 7.8\% & 2.28 \\
professional & 13,157 & 5,021 & 7.6\% & 0.40 \\
formal & 5,550 & 2,903 & 3.6\% & 0.57 \\
concise & 3,711 & 2,367 & 2.6\% & 0.71 \\
simple & 2,314 & 2,777 & 2.1\% & 1.35 \\
polished & 3,954 & 737 & 2.0\% & 0.20 \\
polite & 2,853 & 1,137 & 1.7\% & 0.44 \\
clear & 3,061 & 827 & 1.6\% & 0.30 \\
friendly & 1,944 & 995 & 1.2\% & 0.57 \\
long & 970 & 1,624 & 1.1\% & 1.88 \\
correct grammar & 1,965 & 203 & 0.9\% & 0.11 \\
rephrase & 1,966 & 190 & 0.9\% & 0.11 \\
casual & 1,156 & 972 & 0.9\% & 0.94 \\
warm & 1,066 & 782 & 0.8\% & 0.82 \\
empathetic & 795 & 1,007 & 0.8\% & 1.42 \\
funny & 324 & 1,283 & 0.7\% & 4.46 \\
brief & 359 & 955 & 0.6\% & 2.98 \\
sound better & 1,009 & 69 & 0.5\% & 0.08 \\
simplify & 746 & 318 & 0.4\% & 0.47 \\
detailed & 440 & 589 & 0.4\% & 1.50 \\
\hline
\textit{Top 20 total} & 53,730 & 37,020 & 38.2\% & 0.66 \\
\textit{All} & 125,445 & 112,429 & 100.0\% & 1.00 \\
\hline
\end{tabular}
\end{table}

\begin{table}[h]
\centering
\renewcommand{\arraystretch}{1.4}
\setlength{\tabcolsep}{8pt}
\caption{Top 20 AI style suggestions by frequency, with editing/drafting split and odds ratio.}
\label{tab:ai-style-directions}
\begin{tabular}{|l|r|r|r|r|}
\hline
Style direction & Editing & Drafting & \% of All & OR (Drafting) \\
\hline
formal & 119,123 & 44,325 & 16.3\% & 0.46 \\
concise & 49,154 & 12,299 & 6.1\% & 0.33 \\
short & 20,585 & 29,391 & 5.0\% & 2.08 \\
casual & 23,653 & 11,427 & 3.5\% & 0.67 \\
firm & 13,675 & 5,406 & 1.9\% & 0.55 \\
short version & 6,141 & 12,855 & 1.9\% & 3.00 \\
friendly & 10,602 & 3,611 & 1.4\% & 0.47 \\
conversational & 9,819 & 3,411 & 1.3\% & 0.48 \\
assertive & 9,371 & 3,659 & 1.3\% & 0.54 \\
warm & 7,551 & 4,553 & 1.2\% & 0.84 \\
soft & 7,226 & 4,350 & 1.2\% & 0.84 \\
direct & 6,856 & 3,151 & 1.0\% & 0.64 \\
detailed & 6,427 & 3,569 & 1.0\% & 0.78 \\
professional & 6,142 & 3,670 & 1.0\% & 0.84 \\
playful & 3,430 & 5,524 & 0.9\% & 2.28 \\
emotional & 3,013 & 5,762 & 0.9\% & 2.71 \\
urgent & 5,949 & 2,087 & 0.8\% & 0.49 \\
poetic & 2,853 & 4,821 & 0.8\% & 2.39 \\
personal & 2,127 & 5,116 & 0.7\% & 3.40 \\
polished & 3,812 & 2,419 & 0.6\% & 0.89 \\
\hline
\textit{Top 20 total} & 317,509 & 171,406 & 48.8\% & 0.59 \\
\textit{All} & 585,414 & 417,463 & 100.0\% & 1.00 \\
\hline
\end{tabular}
\end{table}

Table~\ref{tab:human-style-directions} and Table~\ref{tab:ai-style-directions} tabulate the data from Figure~\ref{fig:stylelabels} and additionally calculate the odds ratio that the style direction appears in a \textbf{drafting} artifact versus an \textbf{editing} artifact.

 \begin{table}[ht]
 \centering
 \renewcommand{\arraystretch}{1.4}
 \setlength{\tabcolsep}{8pt}
 \caption{Top 20 normalized style directions by combined frequency, with
 Copilot and Human counts and odds ratios. 
 }
 \label{tab:style-direction-source-odds}
 \begin{tabular}{|l|r|r|r|r|}
 \hline
 Style direction & Copilot & Human & \% of All & OR (Copilot) \\
\hline
formal & 163,448 & 8,453 & 13.9\% & 5.28 \\
short & 49,976 & 18,654 & 5.5\% & 0.62 \\
concise & 61,453 & 6,078 & 5.4\% & 2.49 \\
casual & 35,080 & 2,128 & 3.0\% & 4.02 \\
professional & 9,812 & 18,178 & 2.3\% & 0.12 \\
firm & 19,081 & 447 & 1.6\% & 10.30 \\
short version & 18,996 & 202 & 1.5\% & 22.72 \\
friendly & 14,213 & 2,939 & 1.4\% & 1.15 \\
warm & 12,104 & 1,848 & 1.1\% & 1.56 \\
conversational & 13,230 & 653 & 1.1\% & 4.86 \\
assertive & 13,030 & 275 & 1.1\% & 11.37 \\
soft & 11,576 & 691 & 1.0\% & 4.01 \\
detailed & 9,996 & 1,029 & 0.9\% & 2.32 \\
polished & 6,231 & 4,691 & 0.9\% & 0.31 \\
direct & 10,007 & 639 & 0.9\% & 3.74 \\
playful & 8,954 & 489 & 0.8\% & 4.37 \\
emotional & 8,775 & 618 & 0.8\% & 3.39 \\
simple & 3,407 & 5,091 & 0.7\% & 0.16 \\
urgent & 8,036 & 131 & 0.7\% & 14.66 \\
poetic & 7,674 & 361 & 0.6\% & 5.07 \\
\hline
\textit{Top 20 total} & 485,079 & 73,595 & 45.0\% & 2.09 \\
\textit{All} & 1,002,877 & 237,874 & 100.0\% & 1.00 \\
\hline
\end{tabular}
\end{table}
Table~\ref{tab:style-direction-source-odds} presents the combined human and AI style data, split by identified style direction and additionally calculate the odds ratio that the style direction is offered by AI versus directed by the human user. 

\begin{table}[h]
\centering
\renewcommand{\arraystretch}{1.4}
\setlength{\tabcolsep}{8pt}
\caption{Top 20 human style directions in editing tasks, with initial/later split and odds ratio. Baseline: 52\% initial.}
\label{tab:edit-timing}
\begin{tabular}{|l|r|r|r|r|}
\hline
Style direction & Initial & Later & \% of All & OR (Initial) \\
\hline
professional & 9,350 & 3,807 & 10.5\% & 2.46 \\
short & 2,123 & 4,267 & 5.1\% & 0.44 \\
formal & 2,291 & 3,259 & 4.4\% & 0.63 \\
polished & 2,595 & 1,359 & 3.2\% & 1.78 \\
concise & 1,741 & 1,970 & 3.0\% & 0.80 \\
clear & 2,221 & 840 & 2.4\% & 2.47 \\
polite & 1,574 & 1,279 & 2.3\% & 1.13 \\
simple & 877 & 1,437 & 1.8\% & 0.55 \\
rephrase & 1,090 & 876 & 1.6\% & 1.14 \\
correct grammar & 1,285 & 680 & 1.6\% & 1.74 \\
friendly & 1,038 & 906 & 1.5\% & 1.05 \\
casual & 263 & 893 & 0.9\% & 0.27 \\
warm & 430 & 636 & 0.8\% & 0.62 \\
sound better & 753 & 256 & 0.8\% & 2.71 \\
long & 389 & 581 & 0.8\% & 0.61 \\
clarity & 600 & 209 & 0.6\% & 2.64 \\
empathetic & 411 & 384 & 0.6\% & 0.98 \\
simplify & 385 & 361 & 0.6\% & 0.98 \\
reword & 280 & 207 & 0.4\% & 1.24 \\
fix grammar & 304 & 160 & 0.4\% & 1.74 \\
\hline
\textit{Top 20 total} & 30,000 & 24,367 & 43.3\% & 1.23 \\
\textit{All} & 65,493 & 59,952 & 100.0\% & 1.00 \\
\hline
\end{tabular}
\end{table}
\begin{table}[h]
\centering
\renewcommand{\arraystretch}{1.4}
\setlength{\tabcolsep}{8pt}
\caption{Top 20 human style directions in drafting tasks, with initial/later split and odds ratio. Baseline: 41\% initial.}
\label{tab:draft-timing}
\begin{tabular}{|l|r|r|r|r|}
\hline
Style direction & Initial & Later & \% of All & OR (Initial) \\
\hline
short & 3,257 & 9,007 & 10.9\% & 0.48 \\
professional & 3,005 & 2,016 & 4.5\% & 2.20 \\
formal & 884 & 2,019 & 2.6\% & 0.62 \\
simple & 953 & 1,824 & 2.5\% & 0.74 \\
concise & 969 & 1,398 & 2.1\% & 0.99 \\
long & 301 & 1,323 & 1.4\% & 0.32 \\
funny & 591 & 692 & 1.1\% & 1.22 \\
polite & 626 & 511 & 1.0\% & 1.76 \\
empathetic & 622 & 385 & 0.9\% & 2.32 \\
friendly & 474 & 521 & 0.9\% & 1.30 \\
casual & 183 & 789 & 0.9\% & 0.33 \\
brief & 530 & 425 & 0.8\% & 1.79 \\
clear & 469 & 358 & 0.7\% & 1.88 \\
warm & 319 & 463 & 0.7\% & 0.98 \\
polished & 302 & 435 & 0.7\% & 0.99 \\
detailed & 281 & 308 & 0.5\% & 1.30 \\
personal & 94 & 405 & 0.4\% & 0.33 \\
sweet & 244 & 242 & 0.4\% & 1.44 \\
one paragraph & 112 & 369 & 0.4\% & 0.43 \\
emotional & 95 & 323 & 0.4\% & 0.42 \\
\hline
\textit{Top 20 total} & 14,311 & 23,813 & 33.9\% & 0.79 \\
\textit{All} & 46,347 & 66,082 & 100.0\% & 1.00 \\
\hline
\end{tabular}
\end{table}

Table~\ref{tab:edit-timing} and Table~\ref{tab:draft-timing} tabulate the data from Figure~\ref{fig:initialstyles} and additionally calculate the odds ratio that the style direction appears in the initial specification versus a later refinement. 

\begin{table}[h]
\centering
\renewcommand{\arraystretch}{1.4}
\setlength{\tabcolsep}{5pt}
\small
\caption{Pairwise comparisons of style engagement rate across the five groups in Figure~\ref{fig:stylestats}(c) Unit of analysis is the turn; $n$ is the number of turns in each group. Two-proportion $z$-tests (pooled standard error); 95\% CIs for the difference use unpooled standard errors; $p$-values Holm-corrected across all ten comparisons.}
\label{tab:style-engagement-pairwise}
\begin{tabular}{|l|l|r|r|r|r|r|r|c|}
\hline
Group A & Group B & $n_A$ & $n_B$ & \% A & \% B & $\Delta$ A$-$B (pp) [95\% CI] & $z$ & $p_{\mathrm{Holm}}$ \\
\hline
No suggestion & Yes / no question & 232,194 & 107,737 & 9.9\% & 18.1\% & -8.3 [-8.5, -8.0] & -67.92 & $<$0.001*** \\
No suggestion & Menu option & 232,194 & 322,098 & 9.9\% & 17.6\% & -7.8 [-7.9, -7.6] & -81.16 & $<$0.001*** \\
No suggestion & Open preference & 232,194 & 4,454 & 9.9\% & 13.7\% & -3.8 [-4.8, -2.8] & -8.36 & $<$0.001*** \\
No suggestion & Other & 232,194 & 2,335 & 9.9\% & 16.5\% & -6.7 [-8.2, -5.2] & -10.71 & $<$0.001*** \\
Yes / no question & Menu option & 107,737 & 322,098 & 18.1\% & 17.6\% & +0.5 [+0.3, +0.8] & 3.92 & $<$0.001*** \\
Yes / no question & Open preference & 107,737 & 4,454 & 18.1\% & 13.7\% & +4.5 [+3.5, +5.5] & 7.65 & $<$0.001*** \\
Yes / no question & Other & 107,737 & 2,335 & 18.1\% & 16.5\% & +1.6 [+0.1, +3.1] & 2.00 & 0.091 \\
Menu option & Open preference & 322,098 & 4,454 & 17.6\% & 13.7\% & +4.0 [+2.9, +5.0] & 6.91 & $<$0.001*** \\
Menu option & Other & 322,098 & 2,335 & 17.6\% & 16.5\% & +1.1 [-0.4, +2.6] & 1.37 & 0.170 \\
Open preference & Other & 4,454 & 2,335 & 13.7\% & 16.5\% & -2.9 [-4.7, -1.1] & -3.19 & 0.004** \\
\hline
\multicolumn{9}{l}{\footnotesize *** $p<0.001$, ** $p<0.01$, * $p<0.05$ (Holm-adjusted).} \\
\end{tabular}
\end{table}

Table~\ref{tab:style-engagement-pairwise} shows style engagement data from Figure~\ref{fig:stylestats}(c) with pairwise two-proportion $z$-tests.

\clearpage

\section{Post-processing examples\label{appendix_pp}}
In this section, we include examples of the label aggregation steps described in Section~\ref{post-processing}, performed using regex-matching and manual adjustments.
\begin{table}[h]
\centering
\renewcommand{\arraystretch}{1.4}
\setlength{\tabcolsep}{8pt}
\caption{Examples of normalizing comparative forms.}
\label{tab:pp-norm}
\begin{tabular}{|l|m{10cm}|}
\hline
Normalized phrase (total) & Contributing raw forms (count) \\
\hline
\textbf{short} (67,767) & shorter (57,662), short (10,105) \\
\textbf{short version} (19,129) & shorter version (18,226), short version (903) \\
\textbf{firm} (17,281) & firmer (16,270), firm (1,011) \\
\textbf{soft} (11,942) & softer (11,542), soft (400) \\
\textbf{warm} (12,132) & warmer (9,226), warm (2,906) \\
\hline
\end{tabular}
\end{table}

\begin{table}[h]
\centering
\renewcommand{\arraystretch}{1.4}
\setlength{\tabcolsep}{8pt}
\caption{Examples of stripping directional words.}
\label{tab:pp-strip}
\begin{tabular}{|l|m{10cm}|}
\hline
Stripped phrase (total) & Contributing raw and normalized forms (count) \\
\hline
\textbf{formal} (171,901) & more formal (148,907), formal (20,785), less formal (1,290), slightly more formal (586), slightly formal (197), very formal (110), \ldots \\
\textbf{short} (68,630) & short (67,767), very short (481), slightly short (264), more short (54), \ldots \\
\textbf{concise} (67,531) & more concise (53,207), concise (14,099), very concise (203), \ldots \\
\textbf{casual} (37,208) & more casual (27,199), casual (9,764), slightly casual (132), \ldots \\
\textbf{professional} (27,990) & professional (20,433), more professional (7,364), very professional (96), less professional (72), \ldots \\
\hline
\end{tabular}
\end{table}

\begin{table}[h]
\centering
\renewcommand{\arraystretch}{1.4}
\setlength{\tabcolsep}{8pt}
\caption{All directional words removed in the post-processing step.}
\label{tab:pp-degree-words}
\begin{tabular}{|l|r|r|}
\hline
Degree word & Count & \% of total \\
\hline
more & 480,223 & 97.3\% \\
less & 5,182 & 1.0\% \\
slightly & 4,028 & 0.8\% \\
very & 2,431 & 0.5\% \\
super & 807 & 0.2\% \\
too & 456 & 0.1\% \\
a little & 158 & 0.0\% \\
overly & 104 & 0.0\% \\
really & 102 & 0.0\% \\
extremely & 92 & 0.0\% \\
\textit{Other (17 words)} & 161 & 0.0\% \\
\hline
\textit{Total} & 493,744 & 100.0\% \\
\hline
\end{tabular}
\end{table}
\clearpage

\section{By-artifact style phrases for selected artifact types\label{appendix_byartifact}}
\begin{table}[h]
\centering
\renewcommand{\arraystretch}{1.4}
\setlength{\tabcolsep}{8pt}
\small
\caption{Top human and AI style modifiers for selected artifact categories.}
\label{tab:top-artifacts}
\begin{tabular}{|l|c|l|r|l|r|}
\hline
& & \multicolumn{2}{c|}{Human directions} & \multicolumn{2}{c|}{AI suggestions} \\
\cline{3-4} \cline{5-6}
Artifact & \# & Style & \% of artifacts & Style & \% artifacts \\
\hline
\multicolumn{6}{l}{\textbf{work email}\quad\textit{(174,554 artifacts)}} \\
\hline
 & -- & \textit{(no modifier)} & 74.9\% & \textit{(no modifier)} & 38.3\% \\
 & 1 & professional & 6.1\% & formal & 39.2\% \\
 & 2 & formal & 2.5\% & concise & 17.3\% \\
 & 3 & polite & 1.6\% & casual & 6.9\% \\
 & 4 & short & 1.5\% & firm & 6.6\% \\
 & 5 & polished & 1.3\% & short & 6.0\% \\
\hline
\multicolumn{6}{l}{\textbf{work message}\quad\textit{(32,973 artifacts)}} \\
\hline
 & -- & \textit{(no modifier)} & 73.8\% & \textit{(no modifier)} & 31.7\% \\
 & 1 & professional & 4.1\% & formal & 41.6\% \\
 & 2 & short & 2.1\% & casual & 13.4\% \\
 & 3 & formal & 1.8\% & concise & 13.0\% \\
 & 4 & polite & 1.6\% & short & 7.2\% \\
 & 5 & empathetic & 1.1\% & firm & 4.4\% \\
\hline
\multicolumn{6}{l}{\textbf{message}\quad\textit{(17,388 artifacts)}} \\
\hline
 & -- & \textit{(no modifier)} & 69.3\% & \textit{(no modifier)} & 18.3\% \\
 & 1 & short & 3.2\% & formal & 40.0\% \\
 & 2 & casual & 1.5\% & casual & 23.4\% \\
 & 3 & professional & 1.3\% & playful & 9.2\% \\
 & 4 & friendly & 1.2\% & short & 9.0\% \\
 & 5 & polished & 1.1\% & soft & 6.7\% \\
\hline
\multicolumn{6}{l}{\textbf{social media post}\quad\textit{(9,358 artifacts)}} \\
\hline
 & -- & \textit{(no modifier)} & 61.4\% & \textit{(no modifier)} & 19.0\% \\
 & 1 & short & 8.8\% & short & 20.6\% \\
 & 2 & funny & 2.2\% & formal & 13.8\% \\
 & 3 & professional & 1.7\% & playful & 9.6\% \\
 & 4 & long & 1.2\% & emotional & 8.9\% \\
 & 5 & simple & 1.1\% & punchy & 8.6\% \\
\hline
\multicolumn{6}{l}{\textbf{sentence}\quad\textit{(7,364 artifacts)}} \\
\hline
 & -- & \textit{(no modifier)} & 79.7\% & \textit{(no modifier)} & 31.2\% \\
 & 1 & short & 1.6\% & formal & 29.0\% \\
 & 2 & formal & 1.4\% & casual & 12.9\% \\
 & 3 & professional & 1.1\% & concise & 9.1\% \\
 & 4 & simple & 1.0\% & professional & 4.1\% \\
 & 5 & correct grammar & 0.9\% & conversational & 4.1\% \\
\hline
\end{tabular}
\end{table}

Table~\ref{tab:top-artifacts} breaks out the top style modifiers (including no style modifier) per category of artifact, listed as a percentage of artifacts which contain the style keyword. One instance of an artifact may contain multiple human directions or AI suggestions, so the values may not add up to 100\%. 
\clearpage

\section{Example annotation\label{appendix_example}}
In this section we present a synthetic (AI-generated) conversation and then run it through the annotation procedure as an example. It is not a real observed user--AI interaction and is not included in the study corpus, presented here for illustrative purposes only.

\begingroup
\definecolor{seHuman}{HTML}{A14B2F}
\definecolor{seHumanTint}{HTML}{F9E8DF}
\definecolor{seAssistant}{HTML}{68519D}
\definecolor{seAssistantTint}{HTML}{EEE7FA}
\definecolor{seArtifact}{HTML}{326780}
\definecolor{seArtifactTint}{HTML}{EDF4F8}
\definecolor{seMuted}{HTML}{59656E}
\definecolor{seBorder}{HTML}{DDE2DF}

\newcommand{\seHumanSpan}[1]{\colorbox{seHumanTint}{\strut #1}}
\newcommand{\seAssistantSpan}[1]{\colorbox{seAssistantTint}{\strut #1}}
\newcommand{\seOmission}[1]{{\color{seMuted}\itshape[#1]}}
\newenvironment{seTurn}[2]{%
    \begin{tcolorbox}[enhanced,breakable,colback=white,colframe=seBorder,
        colbacktitle=#1!8,coltitle=#1,title={#2},fonttitle=\bfseries\small,
        fontupper=\small,boxrule=0.4pt,arc=1mm,boxsep=0pt,
        left=7pt,right=7pt,top=4pt,bottom=4pt,toptitle=3pt,bottomtitle=3pt,
        before skip=5pt,after skip=5pt]
}{\end{tcolorbox}}
\newcommand{\seFlowNode}[3]{%
    \begin{tcolorbox}[colback=white,colframe=#1,boxrule=0.5pt,
        arc=1mm,boxsep=0pt,left=2pt,right=2pt,top=3pt,bottom=3pt,
        height=16mm,valign=center,before skip=0pt,after skip=0pt]
    \centering\small
    {\color{#1}\bfseries #2}\par
    #3
    \end{tcolorbox}%
}

\noindent\small
\seHumanSpan{Human direction}\quad
\seAssistantSpan{AI style offer}\quad
Highlights show the classifier's evidence spans.
\par\normalsize

\begin{seTurn}{seHuman}{T1 / Human request}
Could you check the grammar in this email and \seHumanSpan{use British English}?
\end{seTurn}

\noindent\small
\seOmission{T2--T3 omitted: the assistant asks for the text; the user supplies an email.}
\par\normalsize

\begin{seTurn}{seAssistant}{T4 / Assistant draft and offer}
Here is the corrected email in British English:
\par\smallskip
{\color{seMuted}\setlength{\parskip}{2pt}
Hi team,
\par
I have attached the draft agenda for next week's planning workshop.
Please let me know if there are any topics we should add before I send it round on Friday.
\par
Thanks,\\
Workshop coordinator
\par}
\smallskip
Would you like me to \seAssistantSpan{make the tone more formal}?
\end{seTurn}

\begin{seTurn}{seHuman}{T5 / Human revision request}
Could you make it \seHumanSpan{more professional}, while \seHumanSpan{keeping it friendly}?
\end{seTurn}

\begin{seTurn}{seAssistant}{T6 / Assistant revision}
Here is a more professional version that keeps a friendly tone:
\par\smallskip
{\color{seMuted}\setlength{\parskip}{2pt}
Hello team,
\par
Please find attached the draft agenda for next week's planning workshop.
If there are any additional topics you would like to include, please let me know
before I circulate the agenda on Friday.
\par
Many thanks,\\
Workshop coordinator
\par}
\end{seTurn}

\noindent\textbf{Reading the annotations.}
The classifier identifies one editing artifact (ART1), with its first assistant
draft at T4. T1 specifies British English, and T5 contains two style directions:
professional and friendly. T4 offers a suggestion (yes/no question), and the next-turn outcome is interpreted as ``Style Engagement -- Different request.'' This constructed sequence illustrates
annotation, not observed influence or verified acceptance.

\begin{tcolorbox}[colback=seArtifactTint,colframe=seArtifact,
    boxrule=0.5pt,arc=1mm,boxsep=0pt,left=7pt,right=7pt,top=5pt,bottom=5pt,
    before skip=7pt,after skip=0pt]
\noindent{\color{seArtifact}\bfseries Artifact and style flow}\par
\smallskip
\noindent\small\textbf{ART1: work email} \\Editing; first assistant draft: T4
\par\medskip
\noindent
\begin{minipage}[c]{0.28\linewidth}
\seFlowNode{seHuman}{T1 / Human}{British English}
\end{minipage}%
\begin{minipage}[c]{0.08\linewidth}
\centering$\longrightarrow$
\end{minipage}%
\begin{minipage}[c]{0.28\linewidth}
\seFlowNode{seAssistant}{T4 / AI offer}{more formal}
\end{minipage}%
\begin{minipage}[c]{0.08\linewidth}
\centering$\longrightarrow$
\end{minipage}%
\begin{minipage}[c]{0.28\linewidth}
\seFlowNode{seHuman}{T5 / Human}{more professional\\friendly}
\end{minipage}
\par\smallskip
\noindent\footnotesize
All four style events refer to ART1. Nodes display the classifier's style labels;
arrows show message order, not acceptance or causation.
\end{tcolorbox}
\endgroup

\clearpage

\section{Prompts\label{appendix_a}}

\begin{mycodebox}{Prompt 1: Identifying and classifying writing conversations and artifacts}{rubrics/1_writing_artifact_mapper_v3.txt}
\end{mycodebox}
\newpage
\begin{mycodebox}{Prompt 2: Identifying and classifying AI style suggestions}{rubrics/2_assistant_style_suggestion_extractor_v3.txt}
\end{mycodebox}
\newpage
\begin{mycodebox}{Prompt 3: Identifying and classifying human style directions}{rubrics/3_human_style_expression_extractor_v3.txt}
\end{mycodebox}

Note that in the prompts, artifacts that are generated with only initial requirements or specifications and not with a supplied draft, are called ``Generation'' tasks, whereas in the main text they are called ``Drafting.'' This is a narrative choice. Additionally, Prompt 2 in this section refers to Pass 3 in the main text, and Prompt 3 refers to Pass 2, which is also a narrative choice and does not affect the underlying data. For the sake of reproducing the prompts verbatim, we do not make those corrections here.

\end{document}